\documentclass{ieeetj}
\usepackage{cite}
\usepackage{amsmath,amssymb,amsfonts}
\usepackage{graphicx,color}
\usepackage{textcomp}
\usepackage{xcolor}
\usepackage{booktabs}
\usepackage{hyperref}
\usepackage{float}
\renewcommand{\figcapfont}{\fontfamily{\sfdefault}\fontsize{7}{9}\selectfont\bfseries\leftskip0pt\rightskip0pt\parfillskip0pt plus1fil}
\renewcommand{\tablecapfont}{\fontfamily{\sfdefault}\fontsize{7}{9}\selectfont\bfseries\leftskip0pt\rightskip0pt\parfillskip0pt plus1fil}
\makeatletter
\let\utmost@originalmakecaption\@makecaption
\long\def\@makecaption#1#2{%
  \ifx\@captype\@IEEEtablestring
    {\tablecapfont\parindent0pt\noindent
     \textcolor{tmlcncolor}{\tablecapnumfont#1.}\space#2\par}%
    \@IEEEtablecaptionsepspace
  \else
    \utmost@originalmakecaption{#1}{#2}%
  \fi
}
\AtBeginDocument{%
  \setlength\floatsep{0.6\baselineskip plus 0.1\baselineskip minus 0.1\baselineskip}%
  \setlength\textfloatsep{0.9\baselineskip plus 0.2\baselineskip minus 0.3\baselineskip}%
  \setlength\dblfloatsep{0.6\baselineskip plus 0.1\baselineskip minus 0.1\baselineskip}%
  \setlength\dbltextfloatsep{0.9\baselineskip plus 0.2\baselineskip minus 0.3\baselineskip}%
  \setlength\intextsep{0.6\baselineskip plus 0.1\baselineskip minus 0.1\baselineskip}%
  \setlength\abovecaptionskip{0.15\baselineskip}%
  \setlength\belowcaptionskip{4pt}%
  \def\section{\@startsection{section}{1}{\z@}{-8pt \@plus -2pt \@minus -2pt}{0.0001pt}{\sectionfont}}%
  \def\subsection{\@startsection{subsection}{2}{\z@}{-7pt \@plus -2pt \@minus -1pt}{1pt}{\subsectionfont}}%
  \def\subsubsection{\@startsection{subsubsection}{3}{\z@}{-7pt \@plus -2pt \@minus -1pt}{1pt}{\subsubsectionfont}}%
}
\makeatother

\hypersetup{hidelinks}
\AtBeginDocument{\definecolor{tmlcncolor}{cmyk}{0.93,0.59,0.15,0.02}\definecolor{NavyBlue}{RGB}{0,86,125}}

\newcommand{\Sec}[1]{Section~\ref{sec:#1}}
\newcommand{\Subsec}[1]{Section~\ref{subsec:#1}}

\def\OJlogo{}
\def\seclogo{}
\makeatletter
\def\receivedfont#1\par{}
\def\utmost@feet{%
  \def\@evenfoot{\hbox to \textwidth{{\rffont\thepage}\hfill}}%
  \def\@oddfoot{\hbox to \textwidth{\hfill{\rffont\thepage}}}}
\let\utmost@psplain\ps@plain
\let\utmost@psheadings\ps@headings
\def\ps@plain{\utmost@psplain\utmost@feet}
\def\ps@headings{\utmost@psheadings\utmost@feet}
\AtBeginDocument{\utmost@feet}
\makeatother
\def\authorrefmark#1{\ensuremath{^{\textbf{#1}}}}
\begin{document}

\markboth{}{Park {et al.}}

\title{UTMOST: \\A Multi-Task Model for Assessing \\Emotional Speech Synthesis}

\author{Joonyong Park\authorrefmark{1,2}$^{\ast}$, Hounsu Kim\authorrefmark{2,3}$^{\ast}$, Yoonjeong Park\authorrefmark{2}$^{\ast}$, Ryota Kawamatsu\authorrefmark{1}\\ Wataru Nakata\authorrefmark{1,3}, Yuki Saito\authorrefmark{1,3}, Satoru Fukayama\authorrefmark{3}, and Juhan Nam\authorrefmark{2}}
\affil{The University of Tokyo, Tokyo, Japan}
\affil{Korea Advanced Institute of Science and Technology (KAIST), Daejeon, Republic of Korea}
\affil{National Institute of Advanced Industrial Science and Technology (AIST), Tokyo, Japan}
\corresp{Corresponding authors: Yuki Saito (email: yuuki\_saito@ipc.i.u-tokyo.ac.jp), Satoru Fukayama (email: s.fukayama@aist.go.jp), and Juhan Nam (email: juhan.nam@kaist.ac.kr).}
\authornote{$^{\ast}$These authors contributed equally.}

\begin{abstract}
Subjective evaluation of emotional speech synthesis rates two properties of each sample: its quality and how well it conveys the intended emotion.
However, no automatic predictor has covered the second property.
This paper presents UTMOST, a single model that returns quality MOS (qMOS), emotion-similarity MOS (eMOS), valence, arousal, dominance, and the perceived emotion category of the input speech.
The UTMOST model originates from our T02 system for Track 2 of the VoiceMOS Challenge 2026, which achieved the highest utterance-level rank correlation among submitted systems for both required metrics, qMOS and eMOS.
UTMOST consolidates this multi-model system into one model trained on the full training set, with comparable predictive performance.
UTMOST outperforms the official qMOS baseline on the challenge evaluation set and five public MOS predictors on the development set, while remaining competitive on general English and Spanish TTS corpora.
On the challenge evaluation set, it also outperforms emotion2vec+ in perceived-emotion classification and predicts listener-rated emotion similarity more accurately than an emotion2vec+-based category-probability proxy.
We release UTMOST and the T02 system at \url{https://github.com/sarulab-speech/UTMOST}.

\end{abstract}


\maketitle

\section{INTRODUCTION}
\IEEEPARstart{T}{he} perceptual quality of synthesized speech is commonly evaluated through mean opinion score (MOS) listening tests~\cite{itu1996p800}.
A listening test, however, is time-consuming to design, conduct, and analyze, making it impractical to evaluate for frequent evaluation during text-to-speech (TTS) development.
Moreover, MOS scores collected in separate listening tests are not directly comparable because listener populations, evaluation data, and test conditions may differ across studies~\cite{cooper2021voices,minixhofer2025ttsds2}.
Automatic speech quality assessment enables rapid evaluation of TTS systems by predicting listener ratings, while human listening tests remain necessary for final comparisons between systems.

MOS prediction models, developed primarily for \emph{neutral} synthetic speech, have advanced through the VoiceMOS Challenge series~\cite{huang2022voicemos,cooper2023voicemos,huang2024voicemos}.
Their predictions correlate well with listener ratings on established benchmarks, and their scores are used as automatic evaluation metrics for speech synthesis~\cite{saeki2022utmos,baba2024utmosv2,minixhofer2025ttsds2}.
For emotional TTS, however, evaluation must consider not only speech quality but also how well the speech conveys the requested emotion.

Track~2 of the VoiceMOS Challenge 2026~\cite{huang2026voicemos} addresses both aspects by targeting quality and emotion-similarity prediction for \emph{emotional} TTS.
Its listening test collects ratings of speech quality (qMOS) and emotion similarity (eMOS), which measures how well an utterance conveys the requested emotion.
The released training data provide individual listener ratings of both properties, alongside perceived emotion categories and ratings of valence, arousal, and dominance~\cite{cooper2026dataset}.
These annotations enable direct supervised learning of emotion-similarity prediction.
Our Track~2 submission, T02, combines predictions from multiple multi-task models to estimate qMOS and eMOS.
Building on T02, we develop UTMOST, a single multi-task model that replaces this multi-model system and jointly predicts qMOS, eMOS, perceived emotion category, valence, arousal, and dominance.
We release the T02 system and UTMOST at \url{https://github.com/sarulab-speech/UTMOST}.

This paper makes four contributions.
First, we present a multi-task model for predicting speech quality and emotion similarity, with the eMOS branch additionally conditioned on the requested emotion and predicted emotion-category features.
The resulting T02 system achieved the highest utterance-level Spearman's rank correlation coefficient (SRCC) on both required Track 2 targets---qMOS and eMOS.
Second, we consolidate T02 into UTMOST, retaining comparable performance across all six outputs with a single multi-task model.
Third, we evaluate the contributions of UTMOST's components through ablation.
The tested individual component changes yield no statistically significant differences in qMOS or eMOS SRCC, whereas training on qMOS alone reduces qMOS SRCC and leaves the other five outputs without direct supervision.
Fourth, we benchmark UTMOST against five public qMOS predictors on the challenge development set and ten external corpora, characterizing its performance across domains and identifying its strengths and the conditions under which specialized predictors perform better.

The rest of this paper is organized as follows. \Sec{related_work} reviews related work, \Sec{challenge_track} describes the Track~2 data and the relations among its labels, \Sec{system} presents the T02 system, \Sec{challenge_results} reports the challenge results, \Sec{utmost} introduces UTMOST and its ablations, and \Sec{conclusion} concludes the paper.

\section{RELATED WORK}
\label{sec:related_work}
An early approach to automatic MOS prediction for synthetic speech was MOSNet~\cite{lo2019mosnet},
a regressor on spectral features trained on Voice Conversion Challenge~\cite{lorenzotrueba2018vcc} listening tests.
The research trend shifted to using fine-tuned self-supervised encoders: SSL-MOS~\cite{cooper2022generalization} showed that a wav2vec~2.0~\cite{baevski2020wav2vec} or WavLM~\cite{chen2022wavlm} encoder with a linear head outperforms feature-based models across listening tests.
In addition, listener-dependent modeling exploits the disagreement between raters: MBNet~\cite{leng2021mbnet} adds a bias network per listener, LDNet~\cite{huang2022ldnet} conditions on the listener identity, and UTMOS~\cite{saeki2022utmos} combines listener conditioning with stacking over several encoders.
UTMOSv2~\cite{baba2024utmosv2} adds a spectrogram branch and reaches an utterance-level SRCC above 0.9 on the BVCC benchmark~\cite{cooper2021voices}, and SHEET~\cite{huang2024mosbench} trains one SSL-MOS model on eight corpora of the MOS-Bench collection to improve zero-shot transfer.
For degraded natural speech, NISQA~\cite{mittag2021nisqa} and DNSMOS~\cite{reddy2021dnsmos} predict P.800 ratings of transmitted and enhanced speech.
The VoiceMOS Challenge series~\cite{huang2022voicemos,cooper2023voicemos,huang2024voicemos} organized these developments as shared tasks with out-of-domain test sets, and its 2026 edition~\cite{huang2026voicemos} is the first to include emotional speech synthesis, a condition on which none of these predictors has been evaluated.

Speech emotion recognition (SER) model predicts the emotion of an utterance, either as a category or as continuous affect dimensions. emotion2vec~\cite{ma2024emotion2vec} learns emotion representations through self-supervised pre-training and supports categorical recognition through fine-tuned classifiers.
The dimensional model of Wagner et al.~\cite{wagner2023dawn} predicts valence, arousal, and dominance using a fine-tuned wav2vec~2.0 encoder.
These outputs differ from eMOS, which predicts how closely an utterance matches a specified requested emotion on a 1--5 listener-rating scale.
Existing SER models are generally trained on acted or natural human speech such as IEMOCAP~\cite{busso2008iemocap}, rather than on synthesized speech with synthesis artifacts.
Affective speech synthesis is commonly evaluated through subjective listening tests, and its objective evaluation remains an open problem~\cite{triantafyllopoulos2023overview}.

Emotional speech corpora such as ESD~\cite{zhou2022esd}, Expresso~\cite{nguyen2023expresso}, and STUDIES~\cite{saito2022studies} provide emotion-labeled recordings for training speech synthesis models, and IEMOCAP annotates acted dialogue with categorical and dimensional labels.
In contrast, MOS corpora such as BVCC, SOMOS~\cite{maniati2022somos}, and the sets collected in MOS-Bench~\cite{huang2024mosbench} provide listener scores for neutral synthesis, voice conversion, singing~\cite{tang2024singmos}, and transmitted speech~\cite{harte2015tcdvoip,yi2022conferencingspeech}.
However, the emotional corpora do not include listening-test scores of synthesized speech, and the MOS corpora do not include a requested-emotion label.
As of August 2026, Track~2 is, to our knowledge, the only public release that pairs synthesized emotional speech with per-listener ratings of both quality and similarity to the requested emotion~\cite{cooper2026dataset}.

\section{VOICEMOS CHALLENGE 2026 TRACK 2}
\label{sec:challenge_track}
Track~2 of the VoiceMOS Challenge 2026~\cite{huang2026voicemos} targets qMOS and eMOS prediction for synthesized emotional speech, with the requested emotion provided as an input.
The listening test is described in the companion dataset paper~\cite{cooper2026dataset}.
Here, we summarize the dataset and evaluation protocol, then analyze relationships among the labels to motivate our model design.

\subsection{Data and splits}

\begin{table}[t]
\caption{Statistics of the Track 2 data splits~\cite{huang2026voicemos}. Development and evaluation ratings were released as utterance-level means. Parentheses indicate the numbers of sources or speakers unseen in training.}\label{tab:data}
\centering
\setlength{\tabcolsep}{4pt}\scriptsize
\begin{tabular}{@{}lrrr@{}}
\toprule
 & Train & Dev & Eval \\
\midrule
Utterances                    & 12,746 & 2,731 & 2,731 \\
Sources  & 10     & 13 (4) & 14 (4) \\
Speakers & 28     & 21 (2) & 24 (2) \\
Utterances from the held-out system & --- & 1,500 & 1,500 \\
Listener-rating records       & 91,121 & ---   & --- \\
Listeners                     & 262    & ---   & --- \\
\bottomrule
\end{tabular}
\end{table}
Table~\ref{tab:data} summarizes the Track~2 dataset.
The training set contains speech from ten sources: nine emotional TTS systems and the ESD natural-speech corpus~\cite{zhou2022esd}.
We use \emph{sources} to distinguish these speech origins from MOS prediction systems.
It covers five emotions---angry, happy, neutral, sad, and surprise---with texts drawn from the ESD test split.
The TTS systems either clone an ESD speaker's voice from an audio prompt, generate a voice from a text prompt specifying age and gender, or use a preset voice from a commercial API.

The development and evaluation sets assess generalization to conditions unseen during training: new texts, held-out speakers, five held-out emotion--speaker combinations, and one held-out synthesis system per set.
The held-out system in each set generates voices from text prompts and accounts for more than half of that set's utterances.
Only the development and evaluation sets include conversational speech, comprising natural recordings from DailyTalk~\cite{lee2023dailytalk} and speech generated by two TTS systems trained on DailyTalk.

\subsection{Listening test and scoring}

Each listener first rated speech quality, then selected one or more perceived emotion categories, then rated similarity to the requested emotion, and finally rated valence, arousal, and dominance~\cite{huang2026voicemos}.
All five numeric attributes are rated on a 1--5 scale.
Higher quality scores indicate better speech quality, while emotion-similarity scores range from 1 (badly matched) to 5 (very well matched) relative to the requested emotion.
Valence ranges from very negative to very positive, arousal from very calm to very active, and dominance from very weak to very strong.
Perceived emotion categories are selected independently, allowing multiple selections; each category is encoded as 1 if selected and 0 otherwise.
Each training utterance was rated by 4--9 native speakers of US English.
The organizers released all individual training ratings with the corresponding listener IDs.

The organizers evaluate numeric predictions using mean squared error (MSE), linear correlation coefficient (LCC), SRCC, and Kendall's rank correlation coefficient (KTAU) at both the utterance and system levels.
Perceived-emotion category predictions are evaluated using CAT error, the mean absolute difference between predicted category probabilities and listener selection proportions~\cite{huang2026voicemos}.
The final ranking is based on utterance-level SRCCs for qMOS and eMOS.

\begin{figure}[t]
  \centering
  \includegraphics[width=0.7\columnwidth]{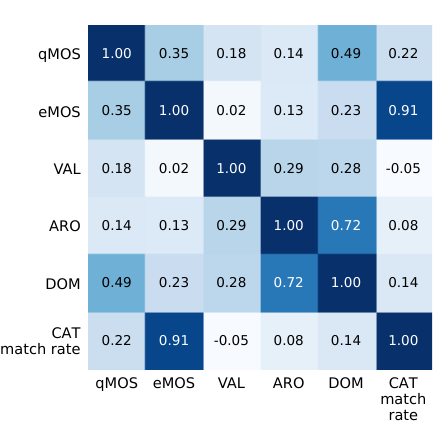}
  \caption{
  Pairwise SRCCs among utterance-level mean ratings and CAT match rate across training utterances.}
  \label{fig:labelcorr}
\end{figure}

\subsection{Relations among the labels}
We first analyzed relationships among the released training labels to guide the choice between independently parameterized prediction heads and cascaded task conditioning.
For this analysis, we average each numeric attribute across listeners for each utterance.
We define \emph{CAT match rate} as the proportion of listeners who selected the requested emotion, ranging from 0 (none) to 1 (all).
Fig.~\ref{fig:labelcorr} shows pairwise SRCCs across training utterances among these five mean scores and CAT match rate.

The strongest association is between eMOS and CAT match rate, with an utterance-level SRCC of 0.91.
Individual emotion-similarity ratings average to 4.31 when the listener selected the requested emotion, compared with 2.03 otherwise.
This strong association motivates using perceived emotion category prediction as an upstream task whose representation conditions eMOS prediction.

After controlling for CAT match rate, eMOS and qMOS retain a partial rank correlation of 0.36 across the training utterances.
This residual association motivates retaining acoustic information in the eMOS branch alongside the category representation.
The remaining targets are predicted by independently parameterized heads from the shared representation and are trained jointly with the category and eMOS tasks.

\section{THE T02 SYSTEM}
\label{sec:system}
\begin{figure*}[!t]
  \centering\includegraphics[width=\textwidth]{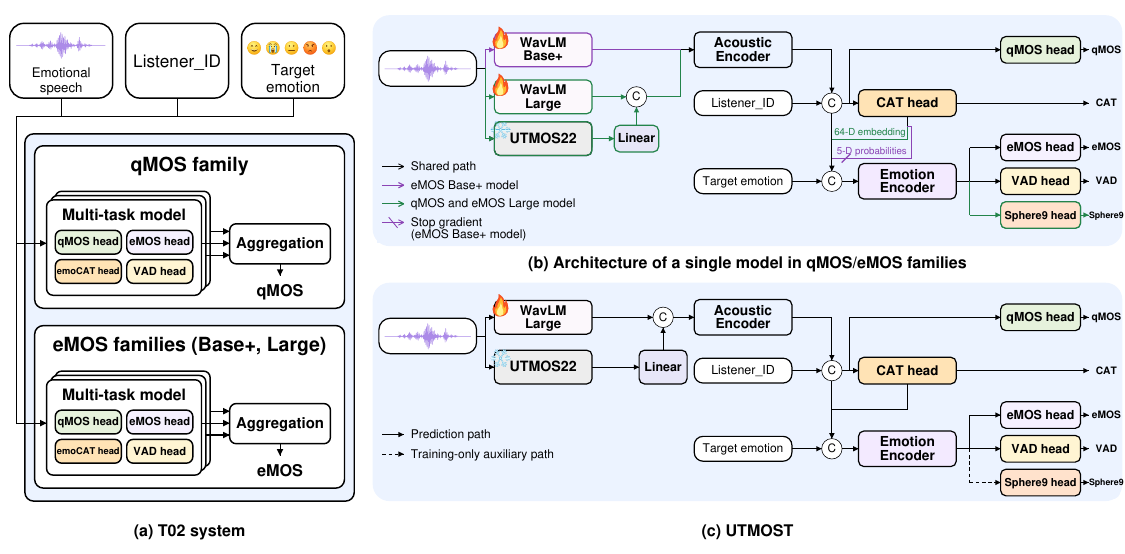}
  \caption{
  Overview of T02 and UTMOST.
  (a) T02 uses fold ensembling for qMOS and cross-family blending for eMOS
  (b) Individual model architectures, with shared paths in black, qMOS/eMOS Large paths in green, and eMOS Base+ paths in purple.
  (c) UTMOST is a single model which jointly predicts all six outputs; Sphere9 is used only during training.
  The qMOS and eMOS heads are trained to predict listener-dependent scores, which are averaged over listener identities at inference to estimate the corresponding MOS.
  Circled C denotes concatenation.
  }\label{fig:arch}
\end{figure*}

\subsection{Shared design}
\label{subsec:shared_design}
The T02 system combines multi-task models for qMOS and eMOS prediction (Fig.~\ref{fig:arch}~(a)).
All models use the same five-fold split by speech source: the nine TTS systems and the ESD natural recordings.
Each fold uses eight sources for training and the remaining two for validation.
We use \emph{family} to denote a group of models sharing the same architecture and training configuration but trained on different cross-validation folds.
A \emph{fold ensemble} averages the raw predictions of the four or five fold models used within a family.

Within each model, a fine-tuned WavLM encoder~\cite{chen2022wavlm} feeds its final hidden states into a bidirectional LSTM, producing 512-dimensional frame-level representations shared across tasks.
The qMOS head concatenates each frame-level representation with a 64-dimensional listener embedding and feeds the result into a multilayer perceptron (MLP).
A scaled and shifted sigmoid maps frame-level scores to $[1,5]$, and averaging over non-padded frames gives the utterance-level prediction.
The eMOS branch combines the shared frame-level representations with the listener embedding, a 32-dimensional requested-emotion embedding, and information from the perceived-emotion category branch.
A single-layer bidirectional LSTM processes this sequence, and the eMOS head produces frame-level scores in $[1,5]$, which are also averaged over non-padded frames.

The CAT head uses five sigmoid outputs to estimate the probability that a listener selects each perceived emotion category.
Three regression heads predict valence, arousal, and dominance (VAD).
Where included, an auxiliary head called \emph{Sphere9} classifies each utterance into one of eight octants of the normalized VAD space or a neutral class, following EmoSphere-SER~\cite{cho2025emosphereser}.

The category branch derives a category representation from the temporal mean and standard deviation of the frame-level representations and uses it to condition the eMOS branch.
The model families differ in the form of this condition and in whether gradients from the eMOS branch propagate back through it.

The listener codebook contains one 64-dimensional embedding for each of the 262 listeners in the training data.
Let $\mathbf{x}$ denote an utterance waveform, $\ell\in\{1,\dots,262\}$ a listener index, and $r\in\{1,\dots,5\}$ the requested emotion, embedded as $\mathbf{e}(r)\in\mathbb{R}^{32}$.
The qMOS and eMOS heads predict listener $\ell$'s individual quality and emotion-similarity ratings, respectively, rather than their means across listeners.
We denote these predictions by $f_{\mathrm{q}}(\mathbf{x},\ell)$ and $f_{\mathrm{e}}(\mathbf{x},\ell,\mathbf{e}(r))$, each in $[1,5]$.
At inference, no listener identity is specified. We average predictions over a fixed subset $\mathcal{S}$ of training listener IDs as a computationally cheaper approximation to LDNet's all-listeners inference~\cite{huang2022ldnet}:
\begin{equation}
\begin{aligned}
\bar f_{\mathrm{q}}(\mathbf{x})
&= \frac{1}{|\mathcal{S}|}
   \sum_{\ell\in\mathcal{S}} f_{\mathrm{q}}(\mathbf{x},\ell), \\
\bar f_{\mathrm{e}}(\mathbf{x},r)
&= \frac{1}{|\mathcal{S}|}
   \sum_{\ell\in\mathcal{S}}
   f_{\mathrm{e}}(\mathbf{x},\ell,\mathbf{e}(r)).
\end{aligned}
\end{equation}
The resulting $\bar f_{\mathrm{q}}$ and $\bar f_{\mathrm{e}}$ estimate qMOS and eMOS, respectively.
By default, we use $k=|S|=64$ listeners selected deterministically at approximately equal intervals across the listener codebook's index range. We analyze the effect of varying $k$ in \Subsec{utmost_component} (Table~\ref{tab:listeners}).

\begin{table}[t]
\caption{Architectural and loss differences among the families used for qMOS and eMOS prediction. Parameter counts are per model and exclude the frozen UTMOS22 feature extractor.}\label{tab:recipe}
\centering
\setlength{\tabcolsep}{6pt}\scriptsize
\begin{tabular}{@{}lcc@{}}
\toprule
 & qMOS, eMOS Large & eMOS Base$+$ \\
\midrule
Speech encoder & WavLM-Large & WavLM Base$+$ \\
UTMOS22 side feature & 1{,}025-d $\to$ 64-d & --- \\
Category conditioning & 64-d embedding & detached probabilities \\
Sphere9 head & yes & no \\
Affect loss $L_{\mathrm{v}}$ & CCC & SmoothL1 \\
qMOS ranking weight $\lambda_{\mathrm{rq}}$ & 0.5 & 0.1 \\
Trainable parameters & 321.9M & 100.0M \\
\bottomrule
\end{tabular}
\end{table}

\subsection{Model families}
The submitted qMOS and eMOS scores use three families: qMOS, eMOS Large, and eMOS Base$+$.
These families share the design above (Fig.~\ref{fig:arch} (b)).
Table~\ref{tab:recipe} summarizes their main architectural and loss differences.

The qMOS family uses WavLM-Large as its speech encoder.
A frozen UTMOS22-Strong model~\cite{saeki2022utmos} provides an additional 1{,}025-dimensional utterance-level feature.
Within UTMOS22, wav2vec2 frame features are concatenated with domain and judge embeddings and passed through a BLSTM.
We concatenate the 1{,}024-dimensional mean of its BLSTM outputs over frames with its mean predicted score over frames, rescaled to $[1,5]$, to obtain this feature.
The feature is projected to 64 dimensions through a linear layer with ReLU activation, repeated across frames, and concatenated with the WavLM states before the shared BLSTM.
The qMOS model passes a 64-dimensional category embedding into the eMOS branch without gradient detachment and includes the Sphere9 head (Fig.~\ref{fig:arch}(b)).

The eMOS Large family uses the same architecture as the qMOS family but is trained on four of the five cross-validation folds with a different batch size, learning rate, and numerical precision.
The Base$+$ family uses a smaller WavLM backbone, omits the UTMOS22 side feature and the Sphere9 head, and conditions the eMOS branch on detached category probabilities (Fig.~\ref{fig:arch}~(b)).
Detachment prevents eMOS gradients from flowing through these probabilities, while the shared acoustic representation remains jointly trained.
The Base$+$ family contains one model per cross-validation fold.

\subsection{Submitted outputs}
\label{subsec:submitted_outputs}
The submitted qMOS score comes from a four-model qMOS fold ensemble, with each model's predictions first averaged over listener embeddings.
The four-fold subset was selected based on its combined development-set leaderboard performance.
The submitted eMOS score combines a five-model Base$+$ fold ensemble and a four-model Large fold ensemble.
In both families, one checkpoint per fold is selected using validation eMOS SRCC, and these checkpoints form the released eMOS components.

For eMOS, each model's predictions are first averaged over listener embeddings, followed by fold ensembling within each family.
Let $s_{\mathrm{Base+}}(\mathbf{x},r)$ and $s_{\mathrm{Large}}(\mathbf{x},r)$ denote the resulting fold-ensemble scores.
For each family $F$, let $\mu_F(\mathcal{D})$ and $\sigma_F(\mathcal{D})$ denote the mean and standard deviation of its scores over the scored set $\mathcal{D}$.
We combine the two fold-ensemble scores with equal weights after z-score standardization, a step we call \emph{cross-family blending}:
\begin{equation}
\begin{aligned}
b(\mathbf{x},r;\mathcal{D})
={}& \frac{1}{2}
\frac{s_{\mathrm{Base+}}(\mathbf{x},r)-\mu_{\mathrm{Base+}}(\mathcal{D})}
     {\sigma_{\mathrm{Base+}}(\mathcal{D})} \\
&+ \frac{1}{2}
\frac{s_{\mathrm{Large}}(\mathbf{x},r)-\mu_{\mathrm{Large}}(\mathcal{D})}
     {\sigma_{\mathrm{Large}}(\mathcal{D})}.
\end{aligned}
\end{equation}

On the development set, the cross-family blend achieved higher eMOS SRCC than either fold ensemble alone and all other candidates we trained.
Because the normalization statistics are computed over $\mathcal{D}$, the blended score depends on the scored set.
The cross-family blend therefore provides a ranking score within $\mathcal{D}$ rather than an independently calibrated MOS prediction.
A single eMOS head scores one utterance on its own, whereas the released blend fixes $\mu$ and $\sigma$ to their evaluation-set values so that it can score single utterances with the ordering reported here.

For CAT, we form fold ensembles of two separate five-model families: listener-v1 Base$+$ and speech-only WavLM-Large trained with a reduce-on-plateau learning-rate schedule.
The submitted CAT output is the element-wise mean of their fold-ensemble probabilities, without z-score standardization.
The submitted VAD predictions come from the eMOS-selected checkpoints of the same four folds used for the qMOS submission.

\subsection{Training objective}
Each training example corresponds to an individual listener rating, shuffled each epoch.
Each example contains the waveform, requested emotion, listener identity, and that listener's labels.
Losses are computed from predictions of individual listeners' utterance-level ratings, obtained by averaging frame-level scores over non-padded frames.
Numeric regression targets retain the original 1--5 rating scale.

The full objective is a weighted sum of seven terms: qMOS and eMOS regression losses ($L_{\mathrm{q}}$, $L_{\mathrm{e}}$), perceived-emotion category binary cross-entropy ($L_{\mathrm{c}}$), affect regression loss ($L_{\mathrm{v}}$), qMOS and eMOS ranking losses ($R_{\mathrm{q}}$, $R_{\mathrm{e}}$), and Sphere9 classification cross-entropy ($L_{\mathrm{s}}$):
\begin{equation}
\begin{aligned}
\mathcal{L}
={}& \lambda_{\mathrm{q}}L_{\mathrm{q}}
   + \lambda_{\mathrm{e}}L_{\mathrm{e}}
   + \lambda_{\mathrm{c}}L_{\mathrm{c}}
   + \lambda_{\mathrm{v}}L_{\mathrm{v}} \\
 &+ \lambda_{\mathrm{rq}}R_{\mathrm{q}}
   + \lambda_{\mathrm{re}}R_{\mathrm{e}}
   + \lambda_{\mathrm{s}}(t)L_{\mathrm{s}}.
\end{aligned}
\end{equation}
Families without a Sphere9 head omit the final term.

$L_{\mathrm{q}}$ and $L_{\mathrm{e}}$ are SmoothL1 losses~\cite{girshick2015fastrcnn} averaged over examples.
$L_{\mathrm{c}}$ is averaged over examples and the five categories.
Depending on the model family, $L_{\mathrm{v}}$ is either a SmoothL1 loss or one minus the concordance correlation coefficient (CCC)~\cite{lin1989ccc} between predictions and ratings, computed over the minibatch for each affect dimension and averaged over the three dimensions.

The three qMOS/eMOS families use $\lambda_{\mathrm{q}}=\lambda_{\mathrm{e}}=1$, $\lambda_{\mathrm{c}}=0.25$, $\lambda_{\mathrm{v}}=0.1$, and $\lambda_{\mathrm{re}}=0.2$, with a SmoothL1 threshold of 1 and a ranking pair-selection threshold $m$ of 0.3.
The qMOS ranking weight, the affect loss, and the Sphere9 configuration differ by family, as listed in Table~\ref{tab:recipe}.

For target $a\in\{\mathrm{q},\mathrm{e}\}$, let
\[
\mathcal{P}_a
= \{(i,j): |y_i^a-y_j^a|>m\}
\]
be the set of minibatch pairs whose ground-truth ratings differ by more than the threshold $m=0.3$.
With $s_{ij}^a=\operatorname{sgn}(y_i^a-y_j^a)$, the RankNet pairwise logistic loss~\cite{burges2005ranknet} encourages predictions to follow the ground-truth ordering:
\begin{equation}
R_a
= \frac{1}{|\mathcal{P}_a|}
  \sum_{(i,j)\in\mathcal{P}_a}
  \log\!\left(1+e^{-s_{ij}^a(\hat{y}_i^a-\hat{y}_j^a)}\right).
\end{equation}

The Sphere9 head provides an auxiliary classification task based on coarse regions of the VAD space, following EmoSphere-SER~\cite{cho2025emosphereser}, which partitions the azimuth and elevation of the spherical VAD vector into $N_{\phi}\times N_{\theta}$ regions. We use $N_{\phi}=4$, $N_{\theta}=2$, and a ninth class at the origin.
Each VAD coordinate is normalized as $(y-3)/2$.
The valence--arousal plane is divided into four quadrants, each further split by the sign of normalized dominance, with zero treated as nonnegative.
Ratings within a radius of $10^{-6}$ of the origin in normalized VAD space form that class.
$L_{\mathrm{s}}$ uses inverse class-frequency weights computed on the training set and normalized over the observed classes.
Its coefficient decays as
\begin{equation}
\lambda_{\mathrm{s}}(t)
= \lambda_{\mathrm{s}}(0)\max(1-t/5,0),
\end{equation}
where $t$ is the zero-based epoch index.
The Sphere9 loss is therefore inactive from epoch $t=5$ onward.

\subsection{Training recipe}
\label{subsec:traomomg_recipe}
The three qMOS/eMOS families use AdamW~\cite{loshchilov2019decoupled} with weight decay $10^{-2}$.
For qMOS, eMOS Large, and eMOS Base$+$, we use the batch sizes of 16, 64, and 16, respectively. The corresponding backbone/head learning rates are $10^{-5}/10^{-4}$, $2\times10^{-5}/2\times10^{-4}$, and $2\times10^{-6}/2\times10^{-5}$.

The qMOS and eMOS Large families use 5\% warmup followed by linear learning-rate decay to a floor of 1\% of the peak rate by epoch 10.
Early stopping monitors validation SRCC with a patience of three epochs, a minimum training duration of eight epochs, and a minimum improvement of 0.002.
For each Base$+$ fold, we continue training the corresponding checkpoint for five additional epochs on that fold's training split.

\section{CHALLENGE RESULTS}
\label{sec:challenge_results}

\begin{table}[t]
\caption{
Official evaluation-set results for T02 on the five numeric targets, with ranks in parentheses.
Utt and Sys denote utterance-level (2,731 utterances) and system-level (14 speech sources) results.
Rank-1 values are bold.
The primary challenge metrics, utterance-level qMOS and eMOS SRCC, are underlined.
}\label{tab:t02full}
\centering
\setlength{\tabcolsep}{3pt}\scriptsize
\resizebox{\columnwidth}{!}{%
\begin{tabular}{@{}llccccc@{}}
\toprule
Level & Metric & QMOS & EMOS & VAL & ARO & DOM \\
\midrule
Utt & MSE & 0.433 (3) & \textbf{0.460 (1)} & 0.325 (4) & 0.222 (2) & 0.244 (3) \\
Utt & LCC & \textbf{0.791 (1)} & \textbf{0.762 (1)} & \textbf{0.725 (1)} & \textbf{0.791 (1)} & 0.705 (3) \\
Utt & SRCC & \underline{\textbf{0.785 (1)}} & \underline{\textbf{0.758 (1)}} & \textbf{0.721 (1)} & \textbf{0.779 (1)} & 0.693 (4) \\
Utt & KTAU & \textbf{0.602 (1)} & \textbf{0.571 (1)} & \textbf{0.543 (1)} & \textbf{0.599 (1)} & 0.516 (4) \\
\midrule
Sys & MSE & 0.044 (4) & 0.042 (3) & 0.023 (3) & 0.012 (2) & 0.031 (3) \\
Sys & LCC & 0.977 (4) & 0.953 (5) & 0.924 (4) & 0.984 (4) & 0.934 (4) \\
Sys & SRCC & 0.956 (5) & 0.938 (5) & 0.877 (4) & 0.912 (5) & 0.881 (4) \\
Sys & KTAU & 0.868 (5) & 0.802 (5) & 0.714 (4) & 0.780 (5) & 0.714 (5) \\
\bottomrule
\end{tabular}}
\end{table}

\begin{table}[t]
\caption{
Official Track~2 evaluation results for the participating systems shown and the B02 baseline~\cite{huang2026voicemos}.
Best values are bold; dashes indicate unreported results.
}\label{tab:main}
\centering
\setlength{\tabcolsep}{2.5pt}\scriptsize
\begin{tabular}{@{}lrrrrrr|cc@{}}
\toprule
 & \multicolumn{5}{c}{Utterance-level SRCC} & \multicolumn{1}{c|}{CAT} & \multicolumn{2}{c}{System-level SRCC} \\
\cmidrule(lr){2-6}
\cmidrule(lr){7-7}
\cmidrule(l){8-9}
Team & QMOS & EMOS & VAL & ARO & DOM & \multicolumn{1}{c|}{ERR$\downarrow$} & QMOS & EMOS \\
\midrule
B02 (baseline) & 0.609 & 0.347 & 0.369 & 0.452 & 0.305 & 0.220 & 0.824 & 0.538 \\
\textbf{T02 (ours)} & \textbf{0.785} & \textbf{0.758} & \textbf{0.721} & \textbf{0.779} & 0.693 & \textbf{0.150} & 0.956 & 0.938 \\
T03 & 0.781 & 0.690 & 0.694 & 0.738 & 0.675 & 0.168 & \textbf{0.982} & 0.947 \\
T05 & 0.770 & 0.737 & 0.705 & 0.778 & \textbf{0.710} & 0.160 & 0.974 & 0.947 \\
T08 & 0.771 & 0.715 & 0.700 & 0.763 & 0.681 & 0.153 & 0.943 & \textbf{0.969} \\
T10 & 0.463 & 0.133 & --- & --- & --- & --- & 0.811 & 0.322 \\
T13 & 0.764 & $-$0.087 & 0.712 & 0.740 & 0.694 & 0.154 & 0.960 & 0.068 \\
T14 & 0.781 & 0.745 & 0.706 & 0.774 & 0.707 & 0.151 & 0.978 & 0.960 \\
\bottomrule
\end{tabular}
\end{table}

Table~\ref{tab:t02full} reports T02's utterance- and system-level results and ranks for the five numeric targets.
Table~\ref{tab:main} compares utterance-level SRCC for the five numeric targets, category error, and system-level qMOS and eMOS SRCC across participating systems and the official baseline.
The T02 system ranks first in all utterance-level metrics compared in Table~\ref{tab:main} except for dominance SRCC. The margins over the second-best systems differ by axis: 0.013 for eMOS SRCC and 0.004 for qMOS SRCC. The corresponding margins for valence SRCC, arousal SRCC, and CAT error are 0.009, 0.001, and 0.001, respectively.
At the system level, however, T02 ranks fifth among the participating systems shown in Table~\ref{tab:main} for both qMOS and eMOS SRCC, computed across 14 speech sources.

Table~\ref{tab:main} shows larger performance differences across teams in eMOS SRCC than in qMOS SRCC: T13 achieves a qMOS SRCC close to the leading teams but a negative eMOS SRCC, while the baseline also falls well below the leading teams in eMOS SRCC.
Table~\ref{tab:emotion} reports utterance-level SRCC by requested emotion.
\begin{table}[t]
\caption{Utterance-level SRCC of the submitted qMOS and eMOS predictions by requested emotion on the evaluation set. $n$ is the number of utterances; SD is the sample standard deviation of utterance-level eMOS labels within each emotion.}\label{tab:emotion}
\centering
\setlength{\tabcolsep}{4pt}\scriptsize
\begin{tabular}{@{}lrccc@{}}
\toprule
Requested emotion & $n$ & eMOS SD & qMOS SRCC & eMOS SRCC \\
\midrule
Angry    & 572 & 1.09 & 0.775 & 0.770 \\
Happy    & 592 & 1.06 & 0.780 & 0.758 \\
Neutral  & 414 & 0.91 & 0.722 & 0.685 \\
Sad      & 577 & 0.92 & 0.824 & 0.743 \\
Surprise & 576 & 0.99 & 0.792 & 0.785 \\
\bottomrule
\end{tabular}
\end{table}
The neutral subset has the lowest SRCC for both qMOS and eMOS.
It is also the smallest subset and has the lowest standard deviation of eMOS labels.

\section{UTMOST: THE UNIFIED SINGLE MODEL}
\label{sec:utmost}
T02 uses a four-model qMOS fold ensemble and a set-dependent cross-family blend of five-model Base$+$ and four-model Large fold ensembles for eMOS.
UTMOST unifies this design into one multi-task model that jointly returns qMOS, eMOS, VAD, and CAT from a shared acoustic representation.
This section describes its data and structure, compares its outputs with the submitted values, and then examines each output in turn.

\begin{table}[t]
\caption{
Evaluation-set comparison of the submitted T02 predictions, UTMOST, and off-the-shelf predictors.
Scores are utterance-level SRCC, except CAT error (lower is better).
The three-seed column reports UTMOST's mean $\pm$ standard deviation.
Off-the-shelf results use the official baseline's UTMOS22 for qMOS, Gemini for eMOS, and emotion2vec$+$ for CAT, and the MSP-Podcast dimension model~\cite{wagner2023dawn} for VAD.
}\label{tab:single}
\centering
\setlength{\tabcolsep}{3pt}\scriptsize

\begin{tabular}{@{}llccc@{}}
\toprule
Output & T02 & UTMOST & UTMOST, 3 seeds & Off-the-shelf \\
\midrule
qMOS  & 0.785 & 0.783 & $0.782\pm0.004$ & 0.609 \\
eMOS  & 0.758 & 0.752 & $0.752\pm0.003$ & 0.347 \\
VAL   & 0.721                        & 0.735  & $0.733\pm0.005$ & 0.360 \\
ARO   & 0.779                        & 0.774  & $0.775\pm0.003$ & 0.679 \\
DOM   & 0.693                        & 0.696  & $0.698\pm0.002$ & 0.507 \\
CAT   & 0.150                        & 0.153  & $0.153\pm0.002$ & 0.220 \\
\bottomrule
\end{tabular}
\end{table}

\begin{table*}[t]
\caption{
UTMOST ablation on the evaluation set. Variants use the full training set (seed 1337) with individual component changes or single-task supervision. Scores are utterance-level SRCC, except CAT error. Dashes indicate outputs without direct task supervision.
}\label{tab:components}
\centering
\setlength{\tabcolsep}{6pt}\scriptsize
\begin{tabular}{@{}lcccccc@{}}
\toprule
Variant & qMOS & eMOS & VAL & ARO & DOM & CAT ERR~$\downarrow$ \\
\midrule
UTMOST (all components) & 0.783 & 0.752 & 0.735 & 0.774 & 0.696 & 0.153 \\
\;\;w/o Sphere9 region head & 0.781 & 0.747 & 0.729 & 0.762 & 0.690 & 0.152 \\
\;\;w/ SmoothL1 affect loss instead of CCC & 0.784 & 0.752 & 0.733 & 0.775 & 0.695 & 0.153 \\
\;\;w/o category conditioning of the eMOS branch & 0.780 & 0.750 & 0.735 & 0.772 & 0.703 & 0.148 \\
\;\;w/o any auxiliary task (qMOS only) & 0.774 & --- & --- & --- & --- & --- \\
\;\;w/o any auxiliary task (eMOS only) & --- & 0.747 & --- & --- & --- & --- \\
\bottomrule
\end{tabular}
\end{table*}

\subsection{Data and model structure}
UTMOST fine-tunes one WavLM-Large model jointly on all six task outputs and augments its shared acoustic representation with fixed side features extracted by a frozen UTMOS22 model.
The eMOS branch is conditioned on a 64-dimensional category embedding, with gradients propagated back to the category branch (Fig.~\ref{fig:arch}(c)).
Training uses CCC loss for the three affect dimensions, an auxiliary Sphere9 classification head, and ranking losses for qMOS and eMOS.
UTMOST was trained after the challenge on all training ratings from the 12{,}746 utterances and 262 listeners.
Early stopping monitors development-set qMOS and eMOS SRCC separately, with a patience of four epochs for each, a minimum training duration of four epochs, and a minimum improvement of 0.001.
Training stops when both patience limits are reached, and the model with the highest development-set qMOS SRCC is selected.
The optimizer, learning rates, batch size, and learning-rate schedule follow the qMOS recipe in \Subsec{traomomg_recipe}.
The model has 321.9M trainable parameters and averages predictions over 64 listener embeddings at inference.
For comparisons on the challenge evaluation set, we use the labels released after the challenge.

\begin{table}[t]
\caption{
Utterance-level SRCC of UTMOST on the evaluation set with predictions averaged over $k$ listener embeddings.
}\label{tab:listeners}
\centering
\setlength{\tabcolsep}{6pt}\scriptsize
\begin{tabular}{@{}lccccc@{}}
\toprule
$k$ & 1 & 4 & 16 & 64 & 262 \\
\midrule
qMOS & 0.777 & 0.780 & 0.781 & 0.783 & 0.782 \\
eMOS & 0.656 & 0.739 & 0.745 & 0.752 & 0.752 \\
\bottomrule
\end{tabular}
\end{table}

\subsection{Submitted values versus UTMOST}
Table~\ref{tab:single} compares UTMOST with the submitted T02 predictions and off-the-shelf predictors across all six targets on the evaluation set.
It also reports the mean and standard deviation across three UTMOST training seeds.
UTMOST achieves a qMOS SRCC of 0.783, compared with 0.785 for the T02 fold ensemble; the paired-bootstrap confidence interval for the difference includes zero.
Its eMOS SRCC is 0.0066 lower than that of the T02 cross-family blend, with a bootstrap confidence interval of $[-0.0122,-0.0012]$ for the difference.
Arousal and dominance SRCC remain close to the submitted values, while valence SRCC increases from 0.721 to 0.735.
CAT error increases from 0.150 to 0.153.
Compared with the off-the-shelf predictors, UTMOST achieves higher SRCC on all five numeric targets and lower CAT error.

\begin{table}[t]
\caption{
Utterance-level SRCC against evaluation-set eMOS. $p$ is the requested-emotion probability from UTMOST's sigmoid outputs or the emotion2vec$+$ posterior mapped to five categories and renormalized.
}\label{tab:pseudo}
\centering
\setlength{\tabcolsep}{3pt}\scriptsize
\begin{tabular}{@{}lc@{}}
\toprule
Predictor of eMOS & SRCC \\
\midrule
Ground-truth CAT match rate                     & 0.882 \\
UTMOST eMOS head                                 & 0.752 \\
UTMOST CAT head, $p$      & 0.718 \\
emotion2vec$+$, $p$            & 0.443 \\
Baseline: Gemini LLM-as-judge (official)               & 0.347 \\
UTMOST qMOS head used as a proxy                 & 0.239 \\
\bottomrule
\end{tabular}
\end{table}

\begin{table*}[t]
\caption{
Quality prediction on ten external corpora and the Track 2 development set, measured by utterance-level SRCC. \textit{Italicized} scores indicate exposure through training or model selection. \textbf{Bold} and \underline{underline} scores mark the best unexposed and exposed models, respectively.
}\label{tab:bench}
\centering
\setlength{\tabcolsep}{7pt}\scriptsize
\begin{tabular}{@{}lrcccccc@{}}
\toprule
Corpus & $n$ & UTMOS22 & UTMOSv2 & SHEET-8 & DNSMOS & NISQA & UTMOST (proposed) \\
\midrule
BVCC subset~\cite{cooper2021voices} & 741 & \textit{0.905} & \underline{\textit{0.946}} & \textit{0.860} & 0.518 & \textbf{0.689} & \textit{0.742} \\
VMC 2026 dev & 2,731 & 0.414 & 0.254 & \textbf{0.436} & 0.225 & 0.071 & \underline{\textit{0.710}} \\
TTSDS2~\cite{minixhofer2025ttsds2} & 460 & 0.222 & 0.290 & \textbf{0.344} & 0.304 & 0.025 & 0.335 \\
HablaMOS~\cite{welford2025spanish} & 329 & 0.416 & 0.525 & 0.554 & 0.474 & 0.467 & \textbf{0.576} \\
BC23~\cite{cooper2023voicemos} & 1,460 & 0.178 & \textbf{0.421} & 0.337 & 0.147 & 0.299 & 0.291 \\
SingMOS~\cite{tang2024singmos} & 2,883 & \textbf{0.480} & 0.458 & \underline{\textit{0.629}} & 0.311 & 0.475 & 0.365 \\
CHiME-7~\cite{leglaive2025chime} & 688 & 0.392 & 0.394 & \textbf{0.638} & 0.452 & 0.377 & 0.536 \\
TMHINT-QI~\cite{chen2022inqss} & 1,600 & 0.636 & 0.568 & \underline{\textit{0.767}} & 0.556 & 0.562 & \textbf{0.677} \\
Tencent~\cite{yi2022conferencingspeech} & 1,600 & 0.658 & 0.575 & \underline{\textit{0.958}} & 0.726 & 0.752 & \textbf{0.781} \\
NISQA test~\cite{mittag2021nisqa} & 712 & \textbf{0.672} & 0.605 & \textit{0.625} & 0.550 & \underline{\textit{0.845}} & 0.572 \\
TCD-VOIP~\cite{harte2015tcdvoip} & 384 & \textbf{0.815} & 0.562 & 0.549 & 0.575 & \underline{\textit{0.843}} & 0.719 \\
\bottomrule
\end{tabular}
\end{table*}

\subsection{What each component contributes}
\label{subsec:utmost_component}
Table~\ref{tab:components} compares individual component changes and single-task training with the full UTMOST model.
Removing the Sphere9 region head, replacing the CCC affect loss with SmoothL1, or removing the category conditioning of the eMOS branch each move qMOS and eMOS by at most 0.005, and every paired-bootstrap interval covers zero.

We also compare joint training with training on qMOS or eMOS alone.
Training on qMOS alone reduces qMOS SRCC by 0.008, with a confidence interval of $[-0.014,-0.003]$.
Training on eMOS alone reduces eMOS SRCC by 0.005, with an interval of $[-0.011,+0.002]$ that covers zero.
In either variant the remaining outputs receive no direct supervision and are not trained for their respective tasks.
In this experiment, joint training improves qMOS SRCC over single-task training, whereas the eMOS difference is not statistically significant.

Table~\ref{tab:listeners} varies the number of listener embeddings $k$ whose predictions UTMOST averages, with indices selected at equal spacing from the 262-entry codebook.
Increasing $k$ from 1 to 64 yields a much larger improvement in eMOS SRCC (0.656 to 0.752) than in qMOS SRCC (0.777 to 0.783).
The paired-bootstrap confidence intervals for these increases are $[+0.0832,+0.1082]$ and $[+0.0025,+0.0085]$, respectively.
Averaging the full codebook leaves both scores within 0.001 of their $k=64$ values.

\begin{table}[t]
\caption{
Utterance-level SRCC against aesthetic ratings for 300 LibriTTS and 150 EARS recordings (ten raters each). PQ, CE, and CU denote production quality, content enjoyment, and content usefulness.
\textbf{Bold}: best of the predictors not trained on aesthetic ratings. \textit{Italics}: exposure through model selection, as the five-emotion averaging was chosen on EARS.}

\label{tab:aes}
\centering
\setlength{\tabcolsep}{3.5pt}\scriptsize
\begin{tabular}{@{}lccc|cc@{}}
\toprule
 & \multicolumn{3}{c|}{All 450} & LibriTTS & EARS \\
Predictor & PQ & CE & CU & CE & CE \\
\midrule
Aesthetics model & 0.706 & 0.507 & 0.550 & 0.547 & 0.415 \\
NISQA                     & \textbf{0.558} & 0.262 & \textbf{0.359} & 0.329 & 0.208 \\
UTMOS22                   & 0.287 & 0.258 & 0.266 & 0.328 & 0.007 \\
UTMOST qMOS head          & 0.336 & \textbf{0.307} & 0.315 & \textbf{0.404} & 0.082 \\
UTMOST eMOS head          & 0.369 & 0.277 & 0.320 & 0.319 & \textbf{\textit{0.401}} \\
\bottomrule
\end{tabular}
\end{table}

\subsection{Comparison with public predictors, by output}
\subsubsection{eMOS}
Table~\ref{tab:pseudo} compares UTMOST's eMOS predictions with its requested-emotion probabilities and qMOS predictions as alternative estimates of emotion similarity.
These three outputs come from the same trained model.
Ground-truth CAT match rate has the highest correlation with eMOS (SRCC = 0.882), consistent with the strong association observed in the training data.
The emotion2vec$+$ requested-emotion probability and the Gemini judge achieve lower SRCCs of 0.443 and 0.347, respectively.
UTMOST's qMOS head is also a poor eMOS proxy (SRCC = 0.239).
Within UTMOST, direct eMOS prediction outperforms the requested-emotion probability from its CAT head by 0.034 in SRCC, with a paired-bootstrap confidence interval of $[+0.025,+0.043]$.

\subsubsection{qMOS}
Table~\ref{tab:bench} compares UTMOST with five public predictors on ten external corpora and the Track~2 development set, each row scoring the same utterances for all predictors.
We distinguish predictors exposed to each evaluation corpus through training or model selection from unexposed predictors, and report the strongest results within each group.
The BVCC row contains the 741 available test utterances out of 1{,}066, so its scores are not comparable with published full-test results, and UTMOST counts as exposed there because its frozen UTMOS22 side feature was trained on BVCC.

On the Track~2 development set, UTMOST achieves a qMOS SRCC of 0.710, compared with 0.436 for SHEET-8, the best unexposed predictor.
This comparison contrasts a model trained and selected on Track~2 data with public predictors evaluated without such adaptation.
On TTSDS2 and HablaMOS, the confidence intervals for UTMOST's differences from SHEET-8 include zero, while UTMOST outperforms UTMOS22 on both corpora.
BC23 evaluates French TTS from the Blizzard Challenge, whose earlier English-language editions also contribute synthesis samples to BVCC~\cite{cooper2023voicemos,cooper2021voices}.
On BC23, UTMOSv2 achieves the highest SRCC, while UTMOST scores below SHEET-8 with a confidence interval for the difference that excludes zero.
SHEET-8 achieves the highest SRCC on SingMOS, CHiME-7, TMHINT-QI, and Tencent, while NISQA leads on the NISQA test sets and TCD-VOIP.
Restricting the comparison to unexposed predictors changes several rankings: UTMOST leads on TMHINT-QI and Tencent, while UTMOS22 leads on SingMOS, the NISQA test sets, and TCD-VOIP.

In a separate comparison, the submitted T02 qMOS fold ensemble shows no statistically significant SRCC difference from SHEET-8 on TTSDS2, HablaMOS, or BC23.
It achieves higher SRCC than UTMOST on BVCC, BC23, SingMOS, Tencent, and NISQA, with confidence intervals for the differences excluding zero.
\vspace{-2mm}

\subsubsection{Emotion category and affect dimensions}
For the optional targets in Table~\ref{tab:single}, UTMOST achieves higher SRCC than the MSP-Podcast dimension model on valence, arousal, and dominance, and lower CAT error than the official emotion2vec$+$ baseline.

\subsection{Transfer to aesthetic ratings of natural speech}
We examine whether UTMOST's emotion-similarity predictions also capture aspects of aesthetic judgments of natural speech.
Table~\ref{tab:aes} reports SRCC on 300 LibriTTS~\cite{zen19_interspeech} and 150 EARS~\cite{richter2024ears} recordings from the Audiobox Aesthetics evaluation release~\cite{tjandra2025aes}.
Each recording has ratings from ten listeners on a 1--10 scale for production quality, content enjoyment, and content usefulness.
UTMOST's eMOS predictions are averaged over listener identities and all five requested-emotion conditions.

Across all 450 recordings, the Audiobox Aesthetics model, trained on ratings of the same axes and scored with the matching output for each attribute, achieves the highest SRCC on all three attributes.
Among the predictors not trained on aesthetic ratings, NISQA leads on production quality and content usefulness, and UTMOST's qMOS head leads on content enjoyment.

On EARS, UTMOST's averaged eMOS predictions achieve a content-enjoyment SRCC of 0.401, against 0.082 for UTMOST's qMOS head.
The eMOS--qMOS difference is 0.319, with a paired-bootstrap confidence interval of $[+0.162,+0.468]$.
It suggests that the eMOS predictions capture aspects of enjoyment not well reflected in the quality predictions on EARS.
On LibriTTS, the qMOS head instead achieves a higher SRCC than the averaged eMOS predictions (0.404 versus 0.319), although the confidence interval for the difference includes zero.

\section{CONCLUSION}
\label{sec:conclusion}
This paper presented T02 and UTMOST for predicting the quality and emotion similarity of synthesized emotional speech.
T02 achieved the highest utterance-level SRCC for both qMOS and eMOS in the VoiceMOS Challenge 2026 Track~2.
UTMOST consolidates T02's multi-model design into a single multi-task model that jointly predicts all six targets, with small reductions in qMOS and eMOS SRCC and higher valence and dominance SRCC.
It outperforms the official quality-prediction baseline on the evaluation set and remains competitive with public predictors on English and Spanish TTS, although its relative performance varies across domains.
Future work will examine transfer to new synthesis systems, languages, and listening-test populations.

\section*{ACKNOWLEDGMENT}
This work was supported by JSPS KAKENHI Grant Number 26KJ0771, JST Moonshot JPMJMS2011, JST BOOST JPMJBY24C9, the AIST policy-based budget project ``R\&D on Generative AI Foundation Models for the Physical Domain,'' and based on results obtained from the BRIDGE Program (R7-H05), implemented by the Cabinet Office, Government of Japan.
\clearpage

\bibliographystyle{IEEEtran}
\bibliography{refs}

@inproceedings{huang2024voicemos,
  author      = {Huang, Wen-Chin and others},
  title       = {The {VoiceMOS} challenge 2024: Beyond speech quality prediction},
  booktitle   = {Proc. IEEE Spoken Lang. Technol. Workshop},
  pages       = {803--810},
  year        = {2024},
  doi         = {10.1109/SLT61566.2024.10832295},
}

@inproceedings{saeki2022utmos,
  author      = {Saeki, Takaaki and Xin, Detai and Nakata, Wataru and Koriyama, Tomoki and Takamichi, Shinnosuke and Saruwatari, Hiroshi},
  title       = {{UTMOS}: {UTokyo-SaruLab} system for {VoiceMOS} challenge 2022},
  booktitle   = {Proc. Interspeech},
  pages       = {4521--4525},
  year        = {2022},
  doi         = {10.21437/Interspeech.2022-439},
}

@article{chen2022wavlm,
  author      = {Chen, Sanyuan and others},
  title       = {{WavLM}: Large-scale self-supervised pre-training for full stack speech processing},
  journal     = {IEEE J. Sel. Topics Signal Process.},
  volume      = {16},
  number      = {6},
  pages       = {1505--1518},
  year        = {2022},
}

@inproceedings{cooper2022generalization,
  author      = {Cooper, Erica and Huang, Wen-Chin and Toda, Tomoki and Yamagishi, Junichi},
  title       = {Generalization ability of {MOS} prediction networks},
  booktitle   = {Proc. IEEE Int. Conf. Acoust., Speech Signal Process.},
  pages       = {8442--8446},
  year        = {2022},
  doi         = {10.1109/ICASSP43922.2022.9746395},
}

@inproceedings{baba2024utmosv2,
  author      = {Baba, Kaito and Nakata, Wataru and Saito, Yuki and Saruwatari, Hiroshi},
  title       = {The {T05} system for the {VoiceMOS} challenge 2024: Transfer learning from deep image classifier to naturalness {MOS} prediction of high-quality synthetic speech},
  booktitle   = {Proc. IEEE Spoken Lang. Technol. Workshop},
  pages       = {818--824},
  year        = {2024},
  doi         = {10.1109/SLT61566.2024.10832315},
}

@inproceedings{cooper2021voices,
  author      = {Cooper, Erica and Yamagishi, Junichi},
  title       = {How do voices from past speech synthesis challenges compare today?},
  booktitle   = {Proc. 11th ISCA Speech Synth. Workshop},
  pages       = {183--188},
  year        = {2021},
  doi         = {10.21437/SSW.2021-32},
}

@inproceedings{maniati2022somos,
  author      = {Maniati, Georgia and others},
  title       = {{SOMOS}: The {Samsung} open {MOS} dataset for the evaluation of neural text-to-speech synthesis},
  booktitle   = {Proc. Interspeech},
  pages       = {2388--2392},
  year        = {2022},
  doi         = {10.21437/Interspeech.2022-10922},
}

@article{huang2024mosbench,
  author      = {Huang, Wen-Chin and Cooper, Erica and Toda, Tomoki},
  title       = {{MOS-Bench}: Benchmarking generalization abilities of subjective speech quality assessment models},
  journal     = {IEEE Trans. Audio Speech Lang. Process.},
  volume      = {34},
  pages       = {2385--2397},
  year        = {2026},
  doi         = {10.1109/TASLPRO.2026.3685883},
}

@inproceedings{lo2019mosnet,
  author      = {Lo, Chen-Chou and others},
  title       = {{MOSNet}: Deep learning-based objective assessment for voice conversion},
  booktitle   = {Proc. Interspeech},
  pages       = {1541--1545},
  year        = {2019},
  doi         = {10.21437/Interspeech.2019-2003},
}

@inproceedings{leng2021mbnet,
  author      = {Leng, Yichong and Tan, Xu and Zhao, Sheng and Soong, Frank and Li, Xiang-Yang and Qin, Tao},
  title       = {{MBNet}: {MOS} prediction for synthesized speech with mean-bias network},
  booktitle   = {Proc. IEEE Int. Conf. Acoust., Speech Signal Process.},
  pages       = {391--395},
  year        = {2021},
  doi         = {10.1109/ICASSP39728.2021.9413877},
}

@inproceedings{huang2022ldnet,
  author      = {Huang, Wen-Chin and Cooper, Erica and Yamagishi, Junichi and Toda, Tomoki},
  title       = {{LDNet}: Unified listener dependent modeling in {MOS} prediction for synthetic speech},
  booktitle   = {Proc. IEEE Int. Conf. Acoust., Speech Signal Process.},
  pages       = {896--900},
  year        = {2022},
}

@inproceedings{huang2022voicemos,
  author      = {Huang, Wen-Chin and Cooper, Erica and Tsao, Yu and Wang, Hsin-Min and Toda, Tomoki and Yamagishi, Junichi},
  title       = {The {VoiceMOS} challenge 2022},
  booktitle   = {Proc. Interspeech},
  pages       = {4536--4540},
  year        = {2022},
  doi         = {10.21437/Interspeech.2022-970},
}

@inproceedings{cooper2023voicemos,
  author      = {Cooper, Erica and Huang, Wen-Chin and Tsao, Yu and Wang, Hsin-Min and Toda, Tomoki and Yamagishi, Junichi},
  title       = {The {VoiceMOS} challenge 2023: Zero-shot subjective speech quality prediction for multiple domains},
  booktitle   = {Proc. IEEE Autom. Speech Recognit. Understanding Workshop},
  pages       = {1--7},
  year        = {2023},
  doi         = {10.1109/ASRU57964.2023.10389763},
}

@inproceedings{mittag2021nisqa,
  author      = {Mittag, Gabriel and Naderi, Babak and Chehadi, Assmaa and M{\"o}ller, Sebastian},
  title       = {{NISQA}: A deep {CNN}-self-attention model for multidimensional speech quality prediction with crowdsourced datasets},
  booktitle   = {Proc. Interspeech},
  pages       = {2127--2131},
  year        = {2021},
}

@inproceedings{reddy2021dnsmos,
  author      = {Reddy, Chandan K. A. and Gopal, Vishak and Cutler, Ross},
  title       = {{DNSMOS}: A non-intrusive perceptual objective speech quality metric to evaluate noise suppressors},
  booktitle   = {Proc. IEEE Int. Conf. Acoust., Speech Signal Process.},
  pages       = {6493--6497},
  year        = {2021},
  doi         = {10.1109/ICASSP39728.2021.9414878},
}

@inproceedings{ma2024emotion2vec,
  author      = {Ma, Ziyang and others},
  title       = {{emotion2vec}: Self-supervised pre-training for speech emotion representation},
  booktitle   = {Findings Assoc. Comput. Linguistics: ACL 2024},
  pages       = {15747--15760},
  year        = {2024},
  doi         = {10.18653/v1/2024.findings-acl.931},
}

@article{wagner2023dawn,
  author      = {Wagner, Johannes and others},
  title       = {Dawn of the transformer era in speech emotion recognition: Closing the valence gap},
  journal     = {IEEE Trans. Pattern Anal. Mach. Intell.},
  volume      = {45},
  number      = {9},
  pages       = {10745--10759},
  year        = {2023},
}

@article{busso2008iemocap,
  author      = {Busso, Carlos and others},
  title       = {{IEMOCAP}: Interactive emotional dyadic motion capture database},
  journal     = {Lang. Resour. Eval.},
  volume      = {42},
  number      = {4},
  pages       = {335--359},
  year        = {2008},
}

@article{zhou2022esd,
  author      = {Zhou, Kun and Sisman, Berrak and Liu, Rui and Li, Haizhou},
  title       = {Emotional voice conversion: Theory, databases and {ESD}},
  journal     = {Speech Commun.},
  volume      = {137},
  pages       = {1--18},
  year        = {2022},
}

@inproceedings{nguyen2023expresso,
  author      = {Nguyen, Tu Anh and others},
  title       = {{EXPRESSO}: A benchmark and analysis of discrete expressive speech resynthesis},
  booktitle   = {Proc. Interspeech},
  pages       = {4823--4827},
  year        = {2023},
  doi         = {10.21437/Interspeech.2023-1905},
}

@inproceedings{saito2022studies,
  author      = {Saito, Yuki and Nishimura, Yuto and Takamichi, Shinnosuke and Tachibana, Kentaro and Saruwatari, Hiroshi},
  title       = {{STUDIES}: Corpus of {Japanese} empathetic dialogue speech towards friendly voice agent},
  booktitle   = {Proc. Interspeech},
  pages       = {5155--5159},
  year        = {2022},
}

@article{triantafyllopoulos2023overview,
  author      = {Triantafyllopoulos, Andreas and others},
  title       = {An overview of affective speech synthesis and conversion in the deep learning era},
  journal     = {Proc. IEEE},
  volume      = {111},
  number      = {10},
  pages       = {1355--1381},
  year        = {2023},
}

@inproceedings{minixhofer2025ttsds2,
  author      = {Minixhofer, Christoph and Klejch, Ond{\v r}ej and Bell, Peter},
  title       = {{TTSDS2}: Resources and benchmark for evaluating human-quality text to speech systems},
  booktitle   = {Proc. Int. Conf. Learn. Represent.},
  year        = {2026},
}

@inproceedings{welford2025spanish,
  author      = {Sosa Welford, Alejandro and Pepino, Leonardo},
  title       = {A dataset for automatic assessment of {TTS} quality in {Spanish}},
  booktitle   = {Proc. Interspeech},
  pages       = {4813--4817},
  year        = {2025},
  doi         = {10.21437/Interspeech.2025-973},
}

@misc{tang2024singmos,
  author      = {Tang, Yuxun and Shi, Jiatong and Wu, Yuning and Jin, Qin},
  title       = {{SingMOS}: An extensive open-source singing voice dataset for {MOS} prediction},
  year        = {2024},
  howpublished= {arXiv:2406.10911},
}

@inproceedings{chen2022inqss,
  author      = {Chen, Yu-Wen and Tsao, Yu},
  title       = {{InQSS}: A speech intelligibility and quality assessment model using a multi-task learning network},
  booktitle   = {Proc. Interspeech},
  pages       = {3088--3092},
  year        = {2022},
  doi         = {10.21437/Interspeech.2022-10153},
}

@inproceedings{yi2022conferencingspeech,
  author      = {Yi, Gaoxiong and others},
  title       = {{ConferencingSpeech} 2022 challenge: Non-intrusive objective speech quality assessment ({NISQA}) challenge for online conferencing applications},
  booktitle   = {Proc. Interspeech},
  pages       = {3308--3312},
  year        = {2022},
  doi         = {10.21437/Interspeech.2022-10597},
}

@inproceedings{harte2015tcdvoip,
  author      = {Harte, Naomi and Gillen, Eoin and Hines, Andrew},
  title       = {{TCD-VoIP}, a research database of degraded speech for assessing quality in {VoIP} applications},
  booktitle   = {Proc. Int. Workshop Qual. Multimedia Exper.},
  pages       = {1--6},
  year        = {2015},
  doi         = {10.1109/QoMEX.2015.7148100},
}

@article{leglaive2025chime,
  author      = {Leglaive, Simon and others},
  title       = {Objective and subjective evaluation of speech enhancement methods in the {UDASE} task of the 7th {CHiME} challenge},
  journal     = {Comput. Speech Lang.},
  volume      = {89},
  year        = {2025},
  note        = {Art. no. 101685},
}

@inproceedings{cooper2026dataset,
  author      = {Cooper, Erica and Gao, Xiaoxue and Okamoto, Takuma and Toda, Tomoki and Chen, Nancy and Kawai, Hisashi},
  title       = {A large-scale dataset of listener impressions of emotional {TTS}},
  booktitle   = {Proc. Interspeech},
  pages       = {4265--4270},
  year        = {2026},
  doi         = {10.21437/Interspeech.2026-1521},
}

@techreport{itu1996p800,
  author      = {{ITU-T}},
  title       = {Methods for subjective determination of transmission quality},
  institution = {International Telecommunication Union},
  type        = {Recommendation},
  number      = {P.800},
  year        = {1996},
}

@article{lin1989ccc,
  author      = {Lin, Lawrence I-Kuei},
  title       = {A concordance correlation coefficient to evaluate reproducibility},
  journal     = {Biometrics},
  volume      = {45},
  number      = {1},
  pages       = {255--268},
  year        = {1989},
}

@inproceedings{burges2005ranknet,
  author      = {Burges, Christopher and others},
  title       = {Learning to rank using gradient descent},
  booktitle   = {Proc. Int. Conf. Mach. Learn.},
  pages       = {89--96},
  year        = {2005},
}

@inproceedings{girshick2015fastrcnn,
  author      = {Girshick, Ross},
  title       = {Fast {R-CNN}},
  booktitle   = {Proc. IEEE Int. Conf. Comput. Vis.},
  pages       = {1440--1448},
  year        = {2015},
}

@inproceedings{loshchilov2019decoupled,
  author      = {Loshchilov, Ilya and Hutter, Frank},
  title       = {Decoupled weight decay regularization},
  booktitle   = {Proc. Int. Conf. Learn. Represent.},
  year        = {2019},
}

@inproceedings{lee2023dailytalk,
  author      = {Lee, Keon and Park, Kyumin and Kim, Daeyoung},
  title       = {{DailyTalk}: Spoken dialogue dataset for conversational text-to-speech},
  booktitle   = {Proc. IEEE Int. Conf. Acoust., Speech Signal Process.},
  pages       = {1--5},
  year        = {2023},
  doi         = {10.1109/ICASSP49357.2023.10095751},
}

@misc{huang2026voicemos,
  author      = {Huang, Wen-Chin and others},
  title       = {The {VoiceMOS} challenge 2026: Evaluating speech enhancement, emotional {TTS} and accented {TTS} systems},
  year        = {2026},
  howpublished= {arXiv:2609.13792},
}

@inproceedings{cho2025emosphereser,
  author      = {Cho, Deok-Hyeon and Oh, Hyung-Seok and Kim, Seung-Bin and Lee, Seong-Whan},
  title       = {{EmoSphere-SER}: Enhancing speech emotion recognition through spherical representation with auxiliary classification},
  booktitle   = {Proc. Interspeech},
  pages       = {4653--4657},
  year        = {2025},
  doi         = {10.21437/Interspeech.2025-1391},
}

@inproceedings{lorenzotrueba2018vcc,
  author      = {Jaime Lorenzo-Trueba and others},
  title       = {The {Voice Conversion Challenge 2018}: Promoting development of parallel and nonparallel methods},
  booktitle   = {Proc. Speaker Lang. Recognit. Workshop},
  pages       = {195--202},
  year        = {2018},
  doi         = {10.21437/Odyssey.2018-28},
}

@inproceedings{baevski2020wav2vec,
  author      = {Baevski, Alexei and Zhou, Henry and Mohamed, Abdelrahman and Auli, Michael},
  title       = {{wav2vec 2.0}: A framework for self-supervised learning of speech representations},
  booktitle   = {Adv. Neural Inf. Process. Syst.},
  volume      = {33},
  pages       = {12449--12460},
  year        = {2020},
}

@misc{tjandra2025aes,
  author      = {Tjandra, Andros and others},
  title       = {{Meta Audiobox Aesthetics}: Unified automatic quality assessment for speech, music, and sound},
  year        = {2025},
  howpublished= {arXiv:2502.05139},
}

@inproceedings{zen19_interspeech,
  author    = {Heiga Zen and others},
  title     = {{LibriTTS: A Corpus Derived from LibriSpeech for Text-to-Speech}},
  year      = {2019},
  booktitle = {Proc. Interspeech},
  pages     = {1526--1530},
  doi       = {10.21437/Interspeech.2019-2441}
}

@inproceedings{richter2024ears,
  title     = {{EARS}: An Anechoic Fullband Speech Dataset Benchmarked for Speech Enhancement and Dereverberation},
  author    = {Richter, Julius and others},
  booktitle = {Proc. Interspeech},
  pages     = {4873--4877},
  year      = {2024},
  doi       = {10.21437/Interspeech.2024-153}
}

\end{document}